\documentclass[11pt,a4paper]{article}
\usepackage[margin=19mm]{geometry}
\usepackage[T1]{fontenc}
\usepackage{newtxtext,newtxmath}
\usepackage{graphicx,booktabs,xcolor,float}
\usepackage[font=small,labelfont=bf]{caption}
\usepackage[backend=bibtex,style=numeric-comp,sorting=none,natbib=true]{biblatex}
\usepackage{xurl}
\usepackage[colorlinks=true,allcolors=blue!45!black]{hyperref}
\usepackage{microtype}
\title{Converging Evidence for AI’s Role in\\Reshaping Empirical Research Practices}
\author{%
  Manuel Tonneau\textsuperscript{1} \quad Benedikt Höltgen\textsuperscript{1} \quad
  Valentin Hofmann\textsuperscript{2,3} \quad Neil Sehgal\textsuperscript{4}\\[2pt]
  Jonas Geiping\textsuperscript{5,6,7} \quad Hause Lin\textsuperscript{8} \quad
  Gillian Bolsover\textsuperscript{1} \quad Paul Röttger\textsuperscript{1}\\[6pt]
  \small \textsuperscript{1}Hasso Plattner Institute, University of Potsdam \quad
  \textsuperscript{2}LMU Munich\\\small
  \textsuperscript{3}Munich Center for Machine Learning\quad
  \small \textsuperscript{4}University of Pennsylvania \quad \textsuperscript{5}ELLIS Institute Tübingen \\
  \small \textsuperscript{6}Tübingen AI Center\quad
   \textsuperscript{7}Max Planck Institute for Intelligent Systems \quad
  \textsuperscript{8}Independent Researcher}
\date{}
\begin{document}
\maketitle
\begin{abstract}
\noindent Scientists increasingly rely on AI agents to write manuscripts and code. Yet the extent to which these agents influence how researchers plan their studies and analyze their data remains unclear. We combined observational analyses of a corpus spanning 2022 to 2026, comprising 1.4 million preprints across three major servers and over half a million peer reviews, with two experiments in which AI agents analyzed data and reviewed scientific papers. In 2026, we observed a surge in preregistration claims and mentions of several statistical methods in preprints, including Holm’s correction for multiple testing. These practices were more common in preprints bearing signs of AI use and were also favored by AI agents in our experiments, who reported them more frequently than the original authors when answering the same research questions with the same data. Strikingly, many of these practices also surged in peer review, where reviewers increasingly mentioned and praised them when reported and encouraged their adoption otherwise, behaviors more common in AI-flagged reviews. Finally, we found that the rise in statistical testing was accompanied by improvements in how researchers reported, applied, and interpreted statistical tests. By contrast, as preregistration claims surged, plans were less often publicly accessible, independently archived, or recorded before results became public, weakening a key safeguard against selective reporting. Together, our findings suggest that researchers’ growing reliance on AI agents is reshaping scientific practice directly through the methods scientists adopt in their own work and indirectly through the methods they recommend to others as peer reviewers. These changes could strengthen some aspects of scientific rigor while weakening others, underscoring the need to scrutinize AI-favored practices before they become scientific norms.
\end{abstract}

Scientists increasingly use AI to conduct research, from planning studies and analyzing data to drafting and reviewing manuscripts~\citep{openai2026science,hermle2026science,codreanu2026science}. 
Delegating research tasks to AI systems may directly change methodological choices, reporting conventions and other research practices.
AI may also shape research practices indirectly, by influencing which methods peer reviewers encourage authors to adopt. 
These AI-induced changes could improve the rigor and reproducibility of scientific research~\citep{musslick2025automating}, but they could also undermine the validity of scientific conclusions if limited human oversight allows flawed analyses or unsupported claims to enter the scientific record~\citep{luo2026automate}.

While AI adoption in academia has been linked to changes in the number, topics, and language of scientific papers~\citep{kusumegi2025production,hao2026focus,kobak2025delving}, evidence on how AI influences research practices has been limited to controlled experiments, which show that AI agents differ systematically from human researchers in the methods they select~\citep{carlon2026thinking,mccully2026research,alizadeh2026homogenize}. As AI use spreads, are the research practices favored by AI agents in these experiments becoming more common in the scientific literature? And if so, how does their implementation hold up to scrutiny?

To address these questions, we analyzed 1.4 million preprints posted on arXiv, bioRxiv, and medRxiv between 2022 and 2026, focusing on two central aspects of empirical research, namely preregistration and statistical inference. To investigate AI's impact on these practices, we traced their prevalence over time and examined whether they were more common in papers bearing signs of AI use. In a first complementary experiment, we asked AI agents to independently answer the original research questions of 200 studies using the same data, which allowed us to test whether agents favored the very practices that surged in preprints. We then examined whether similar changes were apparent in peer review, drawing on an archive of 512,028 public OpenReview reports from January 2022 through November 2026. In a second experiment, we compared the reviews produced by AI agents with those of the original reviewers. Finally, we examined how often preregistration claims could be substantiated and how authors reported and applied statistical tests and interpreted their results.

\section{Results}

\subsection{AI Use and the Rise of AI-Favored Research Practices}

Beginning in early 2026, we observed a surge in preregistration claims and mentions of several statistical methods (Fig.~\ref{fig:overview}A). After accounting for changes in the mix of preprint topics, the share of arXiv preprints in which authors claimed to have preregistered their own study rose 16.2-fold, from 0.09\% in January 2026 to 1.40\% in November ($P < 0.001$).
We further examined changes in statistical practice using a comprehensive catalogue of statistical methods drawn from the feature pages of popular statistical analysis software (SI Appendix, section~\ref{si:method-detection}). Among the 133 methods mentioned in at least ten January preprints, 105 changed in prevalence by less than a factor of two by November, while 11 declined by at least half. Of the 17 methods that at least doubled, 12 were hypothesis tests, multiple-testing corrections, or methods for bootstrapping or constructing confidence intervals, leading us to focus on these three groups in subsequent analyses. More specifically, the share of preprints mentioning any hypothesis tests rose from 5.13\% to 7.61\% (1.48-fold), with larger increases for nonparametric tests (2.15-fold), particularly McNemar’s test (6.75-fold) and the sign test (14.7-fold). The share mentioning multiple-testing corrections rose from 1.06\% to 4.08\% (3.85-fold), driven almost entirely by an 11.7-fold increase in mentions of Holm’s correction, which overtook Bonferroni’s as the most frequently mentioned correction on arXiv (SI Appendix, Fig.~\ref{fig:si-holm}). Mentions of selected named confidence intervals also rose from 0.15\% to 0.78\% (5.23-fold), while the estimated share of preprints reporting bootstrap confidence intervals rose from 0.83\% to 4.76\% (5.72-fold). 

Trends varied by discipline and were particularly pronounced in computer science, where mentions of multiple-testing corrections rose by 5.45 percentage points, compared with 1.02 across all other arXiv fields combined. We observed similar increases on bioRxiv and medRxiv, where mentions of named hypothesis tests, multiple-testing corrections, and bootstrap methods were already more prevalent at baseline and increased proportionally less than on arXiv (SI Appendix, section~\ref{si:collection}).

\begingroup
\setlength{\intextsep}{6pt}
\begin{figure}[H]
\captionsetup{skip=4pt}
\centering
\includegraphics[width=\textwidth]{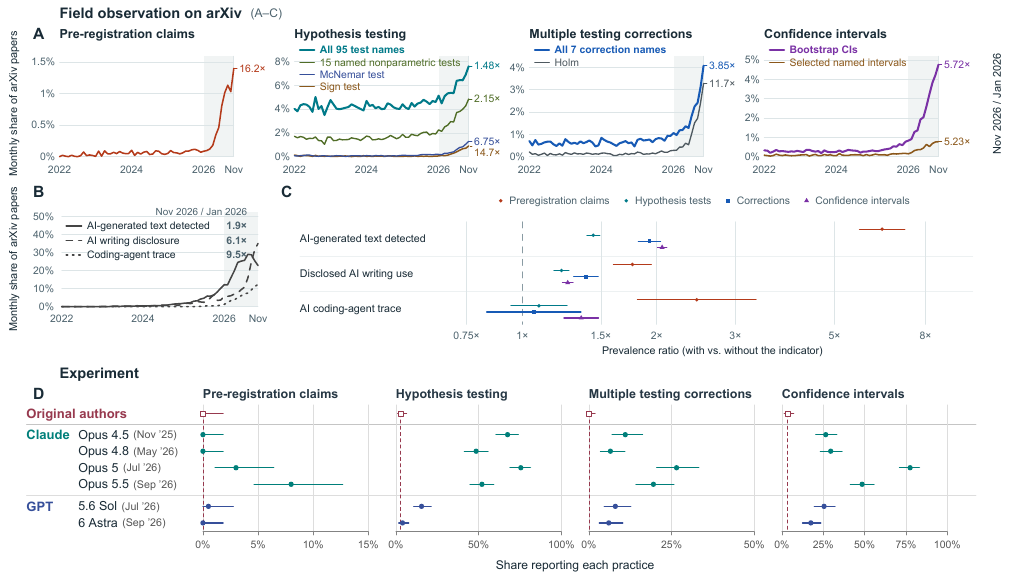}
\caption{\textbf{Research practices favored by AI agents surged in 2026 and were associated with signs of AI use.}
(\textbf{A}) Monthly shares of arXiv preprints in which authors claimed to have preregistered their study, mentioned selected statistical methods, or reported bootstrap confidence intervals. Estimates account for changes in the mix of research topics.
(\textbf{B}) Monthly prevalence of three indicators of AI use. Coding-agent traces are measured only among preprints with accessible public GitHub histories. In A and B, shading marks January--November 2026 and ratios compare November with January.
(\textbf{C}) Prevalence ratios comparing preprints with and without each indicator of AI use in January--November 2026, adjusted for submission month and arXiv category.
(\textbf{D}) Shares of original and AI-generated papers reporting each practice across the same 200 studies in our experiment. Dates in parentheses indicate model releases. Vertical dashed lines mark the original authors' shares. Error bars indicate 95\% confidence intervals.
}
\label{fig:overview}
\end{figure}
\endgroup

The rise in these practices coincided with growing signs of AI use (Fig.~\ref{fig:overview}B). From January to November 2026, the share of arXiv preprints flagged for AI-generated text rose 1.9-fold, while the share explicitly disclosing AI writing assistance rose 6.1-fold. Among preprints with assessable public GitHub histories, the share bearing traces of Claude or Codex use rose 9.5-fold (SI Appendix, section~\ref{si:ai-features}).
At the paper level, all three indicators of AI use were positively associated with all four research practices, with ten of the twelve associations reaching statistical significance (adjusted $P < 0.001$, Fig.~\ref{fig:overview}C). The associations were strongest for preregistration claims, which were 6.40 times as common in preprints flagged for AI-generated text, 1.76 times as common in those disclosing AI writing assistance, and 2.46 times as common in those with coding-agent traces.
For the three statistical practices, prevalence ratios ranged from 1.44 to 2.06 for the text flag and from 1.22 to 1.39 for writing disclosures. Preprints with coding-agent traces were 1.35 times as likely to report a confidence interval, although the associations with mentions of hypothesis tests and multiple-testing corrections were weaker and did not reach statistical significance.

The observed associations alone cannot establish whether AI agent use changed the methodological choices made by researchers. We therefore prompted leading Claude and GPT models available at the time of the identified surge to independently answer the original research questions posed in 200 arXiv studies using the same data (SI Appendix, section~\ref{si:lab-experiment}). All six models reported each of the three statistical practices more frequently than the original authors (adjusted $P < 0.01$ in 17 of 18 comparisons, Fig.~\ref{fig:overview}D), although the differences varied considerably across models. On average, 43.8\% of AI-generated reports mentioned hypothesis tests, compared with 3\% of original papers, with individual models ranging from 4\% to 75.5\%. The corresponding averages were 37.5\% versus 3.5\% for confidence intervals and 12.9\% versus 0\% for multiple-testing corrections. A closer examination of two models revealed that agents also more frequently reported multiple related hypothesis tests bearing on the same conclusion (51\% for Opus 5.5 and 19\% for GPT-5.6 Sol versus 3\% of original papers), creating more occasions for such corrections. Even preregistration claims, absent from all original papers, appeared in 1.9\% of AI-generated reports, reaching 8\% for Opus 5.5. Strikingly, the differences between research choices made by humans and AI were particularly pronounced for exactly those methods that had also surged on arXiv. Across the six models, 29\% of AI-generated reports mentioned at least one method whose prevalence on arXiv had doubled or more in 2026, including Holm correction, McNemar's test, and the sign test, compared with just 1\% of original papers. In contrast, the gap was smaller for methods whose prevalence on arXiv remained within 10\% of its January level in both September and November (18.5\% versus 12.5\%, SI Appendix, section~\ref{si:lab-experiment}).

\subsection{Analysis of AI-Favored Practices in Peer Reviews}

\begin{figure}[H]
\centering
\includegraphics[width=\textwidth]{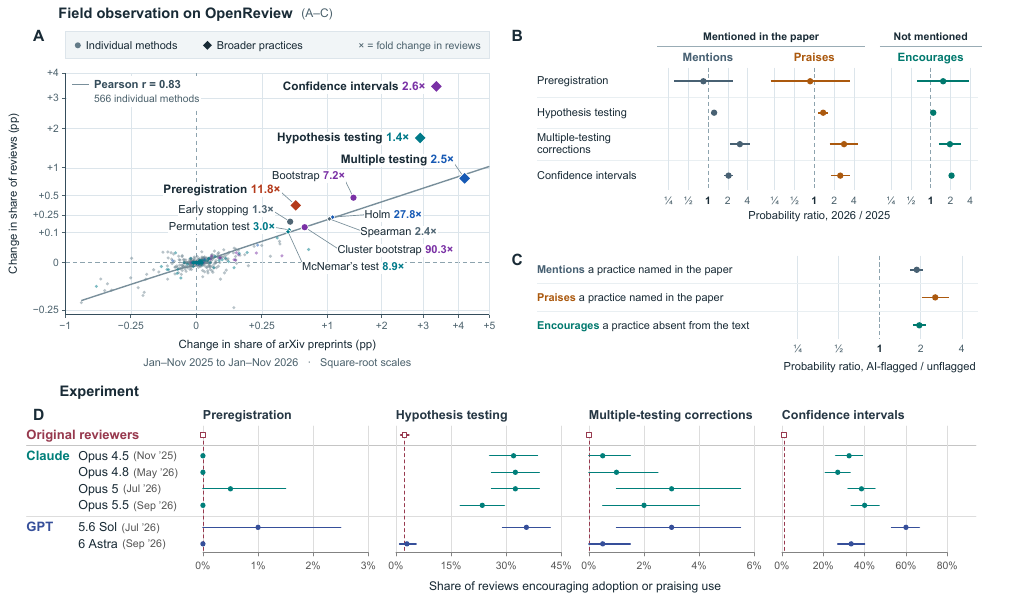}
\caption{\textbf{Reviewers increasingly mention and often endorse the same AI-favored practices that surged in preprints.}
(\textbf{A}) Change in how often arXiv preprints and OpenReview peer reviews mentioned each of 566 statistical methods from \hyperref[si:method-detection]{Stata’s catalogue} (circles) and the four broader research practices we focus on (diamonds), comparing January--November 2025 with the same months in 2026. The regression line and correlation are based on the 566 individual methods. Labels show fold increases in reviews for the seven methods ranking among the top ten in both sources and the four broader practices. 
(\textbf{B}) Among reviews matched to submitted manuscripts, changes in the probability that reviewers mentioned or praised a practice when it was mentioned in the manuscript, or encouraged its adoption when it was not. Ratios compare 2026 with 2025 over the same months as in A.
(\textbf{C}) Probability ratios for mentions, praise, and encouragement in reviews flagged for AI-generated text versus unflagged reviews of the same submission in January--November 2026.
(\textbf{D}) Shares of original and AI-generated reviews encouraging or praising each practice across the same 200 submissions. Dates in parentheses indicate model releases. Dashed lines mark the original reviewers' shares. Throughout B--D, encouragement includes explicit recommendations to adopt a practice and criticism of its absence. Error bars indicate 95\% confidence intervals. See SI Appendix, section~\ref{si:peerreview}, for details on manuscript matching and review classification.}
\label{fig:peerreview}
\end{figure}

Remarkably, changes in the prevalence of statistical methods in peer reviews on OpenReview closely mirrored those in arXiv preprints (Pearson’s $r = 0.83$ across 566 methods, Fig.~\ref{fig:peerreview}A). Comparing January--November 2025 with the same period in 2026, seven of the ten methods with the largest percentage-point increases in preprints also ranked among the top ten in reviews, including McNemar's test, the Holm correction, and bootstrapping. For six of these seven methods, the relative increase was even greater in reviews, with mentions of the Holm correction, for instance, rising 27.8-fold in reviews compared with 7.4-fold in preprints. To assess whether these increases simply reflected changes in the manuscripts under review, we examined 185,346 reviews that we could match to manuscripts (Fig.~\ref{fig:peerreview}B). Across all three statistical practices, reviewers were increasingly likely to mention and praise a practice when it was mentioned in the manuscript, and to encourage its adoption when it was not. For confidence intervals, for instance, the corresponding probabilities increased 2.06-fold, 2.48-fold, and 2.07-fold, respectively. Estimates for preregistration were less conclusive. As in preprints, these practices were also associated with signs of AI use. Compared with unflagged reviews of the same submission, reviews flagged for AI-generated text were 1.87 times as likely to mention a reported practice, 2.55 times as likely to praise its use, and 1.95 times as likely to encourage adoption of an unreported practice (Fig.~\ref{fig:peerreview}C).

We then asked the same six models from the analysis experiment to write peer reviews using a general prompt and compared their responses with the original reviews of 200 matched OpenReview submissions (Fig.~\ref{fig:peerreview}D). AI-generated reviews were much more likely than the original reviews to encourage or praise hypothesis testing and the use of confidence intervals, although the size of these differences varied across models. For hypothesis testing, the share averaged 26.5\% across models (from 3.0\% for GPT-6 Astra to 35.5\% for GPT-5.6 Sol), compared with 2.3\% of original reviews. The corresponding shares for confidence intervals were 38.6\% and 1.1\%, with individual models ranging from 27.0\% to 60.0\%. AI-generated reviews rarely encouraged or praised multiple-testing corrections (at most 3.0\%) and seldom recommended preregistration (at most 1.0\%), which none of the submissions reported. Together, our observational and experimental findings provide converging evidence that the growing use of AI is reshaping both the conduct and evaluation of research.

\subsection{Implications for Scientific Rigor}

\begin{figure}[H]
\centering
\includegraphics[width=\textwidth]{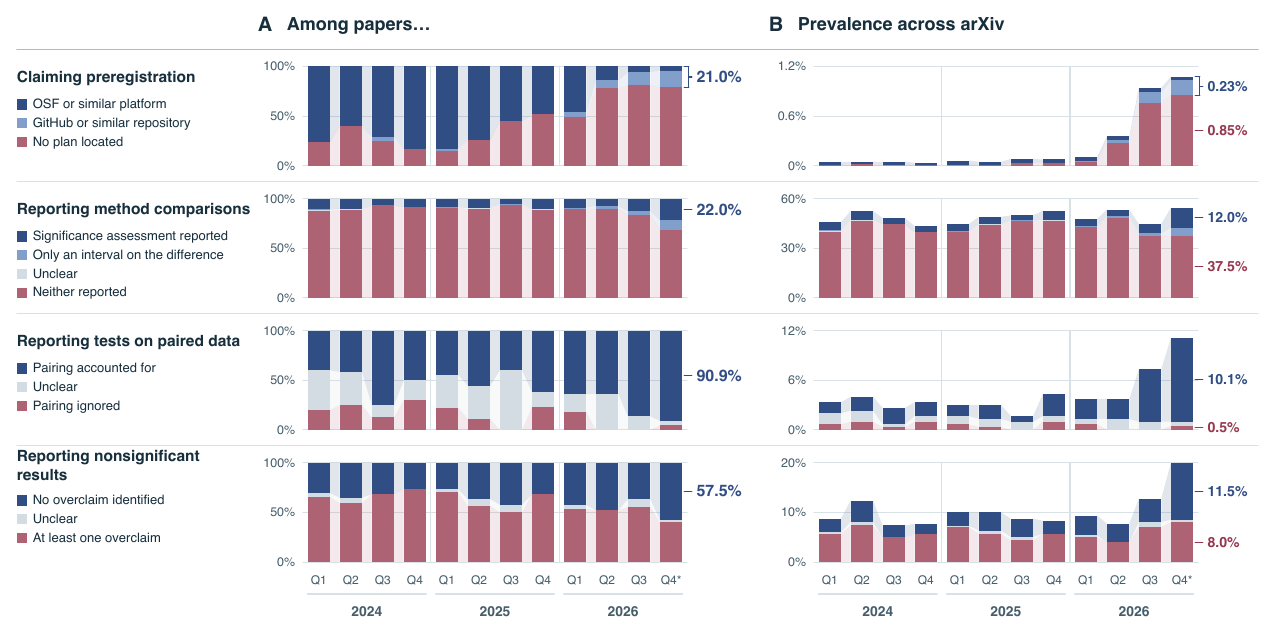}

\caption{\textbf{Preregistration and statistical inference in arXiv preprints.}
Quarterly prevalence of each outcome among (\textbf{A}) preprints meeting the condition described in each row and (\textbf{B}) all preprints assessed for that check. For example, the bottom row shows how often authors overinterpreted nonsignificant results among preprints reporting such results (A) and across all assessed preprints (B). Preregistration estimates cover the full screened corpus. The three statistical checks use the same random sample of 100 preprints per month. Brackets indicate the share with an accessible preregistration plan. Q4* covers October--November 2026.}
\label{fig:practiceaudit}
\end{figure}

Our results strongly suggest that AI is changing empirical research practices.
However, the implications of these AI-induced changes for the quality and rigor of scientific research remain unclear. 
Most of the practices we examined could strengthen scientific rigor if used appropriately.
We therefore examined four indicators of scientific rigor relating to preregistration and statistical inference in arXiv preprints (Fig.~\ref{fig:practiceaudit}). We assessed whether preregistration claims were supported by accessible, prospectively recorded plans. We also examined whether authors reported assessing the statistical significance of differences between methods. To investigate how authors applied and interpreted statistical tests, we focused on two well-documented pitfalls, namely failing to account for paired observations and interpreting nonsignificant results as evidence of no difference~\citep{makin2019mistakes}.

As preregistration claims surged on arXiv, the share for which we could locate a plan fell from 73\% in 2024 to 21\% in October--November 2026 ($P < 0.001$, Fig.~\ref{fig:practiceaudit}A). Although claims supported by an accessible plan became seven times as common across arXiv, claims for which we could locate no plan therefore accounted for four-fifths of the overall increase (Fig.~\ref{fig:practiceaudit}B).
There was also a substantial shift in where plans were shared.
Whereas all but one of the plans located in 2024 were hosted on registration or deposit platforms such as OSF or AsPredicted, 81\% of plans located in October--November 2026 were found only in code repositories uploaded by authors ($P < 0.001$). Notably these repositories are not well-suited as registration platforms, given that authors remain in control over the uploaded history. This shift was accompanied by an apparent change in the nature of preregistration plans, as suggested by our qualitative review, from research questions and hypotheses for studies involving human participants to specifications of computational experiments, sometimes in machine-readable formats such as JSON or YAML (SI Appendix, section~\ref{si:plan-formats}). Crucially, preregistration requires researchers to record their analysis plans before seeing the results, allowing readers to distinguish planned from exploratory analyses~\citep{nosek2018preregistration}. Yet only 30\% of dated plans in October--November 2026 were recorded before the earliest public result we could identify, down from 96\% in 2024 ($P < 0.001$). A further 44\% of dated plans were recorded alongside the results and 8\% strictly afterwards, including 5\% of all dated plans that first appeared in code repositories after the initial arXiv submission itself (SI Appendix, section~\ref{si:prereg-evidence}).

By contrast, we found improvements across all three indicators of statistical practice we examined (Fig.~\ref{fig:practiceaudit}A). Among preprints comparing the performance of different methods, the share reporting whether the observed differences were statistically significant more than doubled, from 9.2\% in 2024 to 22.0\% in October--November 2026 ($P = 0.0015$). Among preprints reporting hypothesis tests on paired observations, the share using tests that accounted for the pairing rose from 50.0\% to 90.9\% ($P = 0.006$).
Similarly, among preprints reporting nonsignificant results, the share interpreting at least one such result as evidence of no difference fell from 65.7\% in 2024 to 40.0\% in October--November 2026 ($P = 0.016$). Over the same period, however, nonsignificant results themselves became considerably more common, with the share of preprints reporting them increasing from 9.0\% to 20.0\% ($P < 0.001$). Consequently, despite improvements in how researchers interpreted nonsignificant results, we observed no clear decline in the share of all assessed preprints overinterpreting them (5.9\% versus 8.0\%, $P = 0.268$, Fig.~\ref{fig:practiceaudit}B).

\section{Discussion}

We found converging evidence suggesting that AI is reshaping how scientists plan their studies, analyze data, and draw conclusions. Preregistration claims and mentions of inferential methods surged on arXiv, were associated with several indicators of AI use, and were more common among AI agents than human researchers answering the same questions with the same data. Our findings complement earlier experimental evidence of systematic differences in methodological choices between agents and human researchers~\citep{carlon2026thinking,mccully2026research} by showing that scientific preprints increasingly reflect the methodological preferences of AI agents. They also extend concurrent work on ICLR submissions~\citep{schirmer2026holm} by documenting similar increases in mentions of statistical methods across arXiv, bioRxiv, and medRxiv and linking these practices to indicators of AI use in individual preprints. Strikingly, many of the same methods also surged in peer reviews, where reviewers frequently encouraged their adoption or praised their use. Taken together, our findings suggest that the documented delegation of research tasks to AI agents~\citep{openai2026science,hermle2026science,codreanu2026science} is changing scientific practices both directly, through their role in data analysis, and indirectly, through their use in peer review.

\looseness -1 The growing influence of AI agents could help address long-standing shortcomings in empirical research practices.
Their greater propensity to conduct statistical tests, for instance, may be particularly beneficial in fields such as computer science, where our findings echo earlier work documenting the historically limited and often inadequate use of statistical testing~\citep{dror2018hitchhikers,bean2025measuring,ikhwantri2026significance}.
Encouragingly, the rise in statistical testing in preprints was accompanied by improvements in how researchers accounted for paired observations and interpreted nonsignificant results.
Agents also appear to have adopted some of the conventions that accompany statistical testing, including multiple-testing corrections and preregistration.
Such safeguards against false positives and selective reporting become increasingly important as AI reduces the cost of statistical exploration~\citep{bertran2026analysts,gunsilius2026inference}.
AI agents may even accelerate the adoption of long-standing methodological recommendations, as illustrated by Holm's correction, which overtook the simpler but unnecessarily conservative Bonferroni correction~\citep{aickin1996adjusting} to become the de facto standard on arXiv in 2026.

On the other hand, the emergence of a \textit{machine culture} in science~\citep{brinkmann2023machine} may also carry epistemic risks.
AI agents may adopt established scientific conventions while altering their meaning, as in the case of preregistration, which is being reduced from a verifiable commitment to a form of internal research documentation offering little protection against selective reporting~\citep{nosek2018preregistration}.
Peer review could help identify such departures from established practice. However, we found that AI agents, which are already used at scale in peer review~\citep{thakkar2026feedback,biswas2026pilot}, often encouraged or praised practices they themselves favored when conducting research.
When authors and reviewers alike rely on AI agents, this overlap could create a feedback loop~\citep{yang2026epistemic} in which peer review reinforces the very methodological choices it is meant to scrutinize~\citep{longino1990science}.
This could foster undue methodological homogenization, even among researchers who never use AI, as they draw on the literature and anticipate reviewers' expectations when making methodological choices~\citep{messeri2024understanding,alizadeh2026homogenize,alizadeh2026intervention,brinkmann2026propagation}.
At a time when even domain experts readily defer to their agents' methodological judgment~\citep{herdagdelen2026aligned}, our findings underscore the crucial role of informed human oversight in determining which AI-favored practices merit wider adoption and under what conditions.

Our study has several limitations that motivate future research.
First, our indicators capture AI use imperfectly.
We could only assess coding-agent traces in preprints with publicly accessible GitHub histories. The performance of AI text detectors may also vary across models and over time.
The apparent leveling off in the share of preprints flagged for AI-generated text in late 2026 could thus partly reflect difficulties detecting text generated by newer models.
Moreover, even when we identified signs of AI use, we could not establish which methodological decisions, if any, researchers delegated to AI agents.
Second, our analysis of preprints necessarily relies on what researchers report and make publicly available.
A preregistration plan made public alongside the results, for instance, may well have been drawn up in advance, although readers have little means of verifying this.
Finally, our assessment of scientific rigor was limited to four indicators on arXiv, leaving open how AI affects other aspects of empirical research, including selective reporting and the reproducibility of findings.
Despite these limitations, our findings provide converging evidence that AI is already reshaping how scientific knowledge is produced and evaluated, raising the prospect that the methodological preferences of a few AI models developed by private companies could become scientific norms across entire disciplines.
Whether these changes ultimately strengthen or undermine scientific rigor will depend in part on how the scientific community evaluates these emerging norms and the standards it sets for their adoption.

\clearpage{\small\sloppy\printbibliography[title={References}]}

\clearpage
\begin{refsection}
\appendix
\setcounter{secnumdepth}{3}
\renewcommand{\thesubsection}{S\arabic{subsection}}
\renewcommand{\theHsubsection}{SI.\arabic{subsection}}
\setcounter{figure}{0}
\setcounter{table}{0}
\renewcommand{\thefigure}{S\arabic{figure}}
\renewcommand{\thetable}{S\arabic{table}}
\renewcommand{\theHfigure}{SI.\arabic{figure}}
\renewcommand{\theHtable}{SI.\arabic{table}}

\section*{Supplementary Information}
We describe how we tracked research practices in preprints (\ref{si:collection}), identified signs of AI use (\ref{si:ai-features}), compared analyses of the same data by AI agents and human researchers (\ref{si:lab-experiment}), examined peer reviews (\ref{si:peerreview}), and assessed preregistration claims and statistical practices (\ref{si:figure2-audit}).

\subsection{Preprints (Fig.~\ref{fig:overview}A)}
\label{si:collection}\label{si:method-detection}
In the fall of 2026, we collected preprints from arXiv, bioRxiv, and medRxiv through Amazon Web Services (AWS). Our sample spanned January 2022 through November 2026 and comprised 1,132,802 arXiv preprints, 218,144 bioRxiv preprints, and 64,884 medRxiv preprints.

\textbf{Code availability.} We searched arXiv preprints and associated project pages for links to public GitHub repositories containing the authors' code. We identified at least one such repository for 13.4\% of arXiv preprints. To validate this procedure, we randomly selected ten preprints with a repository match and ten without. Manual and automated searches agreed in 17 of 20 cases.

\textbf{Preregistration.} We searched for variants of \emph{preregister} and \emph{preregistration} (first versions on arXiv). We counted claims flagged by Qwen3.8-27B only if Claude Opus 5.5 independently confirmed them with high confidence. We evaluated the precision of our pipeline by having a coauthor manually review 40 flagged preprints, 20 from 2022--2025 and 20 from 2026. In all 40 cases, the authors claimed to have preregistered their own study.

\textbf{Statistical methods.} We searched the main text of preprints on all three servers for 566 methods from \href{https://www.stata.com/features/overview/}{Stata's catalogue} and their synonyms. We counted each method or group once per preprint, including mentions of other studies.

\textbf{Prevalence study.} We tracked the monthly prevalence of the 133 methods mentioned in at least ten arXiv preprints in January 2026. We focused on the three families represented by the three fastest-growing methods. Together, these families accounted for 12 of the 20 largest fold increases by November. Fig.~\ref{fig:overview}A covers 95 hypothesis tests (15 nonparametric), seven multiple-testing corrections, and seven named confidence intervals plus bootstrap intervals. To keep the mix of research fields constant, we weighted monthly estimates to match each server's mix in January--August 2025. 

\begin{center}
\small
\begin{tabular*}{\linewidth}{@{\extracolsep{\fill}}lrrr@{}}
\toprule
Mentions (\%, January $\to$ November 2026) & arXiv & bioRxiv & medRxiv \\
\midrule
Hypothesis tests & $5.13 \to 7.61$ & $64.31 \to 66.77$ & $45.89 \to 50.84$ \\
Multiple-testing corrections & $1.06 \to 4.08$ & $10.03 \to 16.26$ & $10.06 \to 13.88$ \\
Bootstrap methods & $1.38 \to 5.60$ & $2.13 \to 6.24$ & $4.12 \to 11.85$ \\
\bottomrule
\end{tabular*}
\end{center}

We compared January with November 2026 using two-sided exact tests that accounted for primary arXiv category. We tested preregistration separately and applied Holm's correction~\citep{holm1979sequential} across all 566 methods. Of the 17 methods that at least doubled in prevalence, 16 showed significant increases (adjusted $P < 0.05$).

{\clubpenalty=10000 \textbf{Bootstrap confidence intervals.} The table in section~\ref{si:collection} counts mentions of 11 bootstrap methods. For Fig.~\ref{fig:overview}A, we used the surrounding text to tell whether authors used bootstrapping to construct confidence intervals. We trained a logistic regression using the wording and proximity of terms related to bootstrapping and confidence intervals, based on 390 unambiguous cases from a random sample of 400 preprints. The model correctly classified 62 of 68 cases from other months (91\% accuracy). A paper could contribute to both confidence interval curves.\par}

\begin{figure}[H]
\centering
\includegraphics[width=\linewidth]{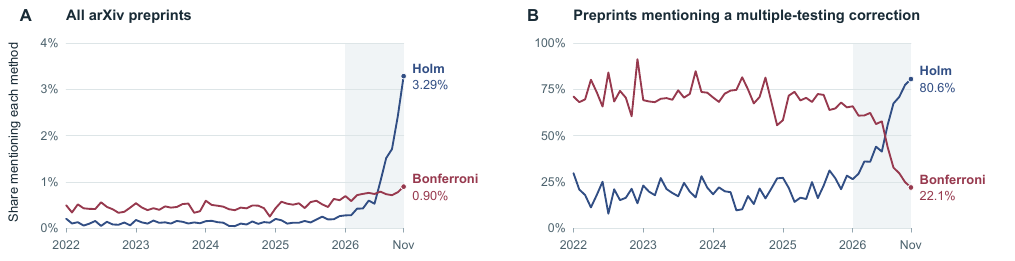}
\caption{\textbf{Holm overtook Bonferroni as the most frequently mentioned correction on arXiv.}
Monthly shares of arXiv preprints mentioning each method among (\textbf{A}) all screened preprints and (\textbf{B}) those mentioning any of the seven corrections. We adjusted both panels for subject mix. A paper could mention both methods. Shading marks January--November 2026.}
\label{fig:si-holm}
\end{figure}

\textbf{Additional results on multiple-testing corrections.} Among arXiv preprints mentioning at least one of the seven multiple-testing corrections we identified in Stata's catalogue, the share mentioning Holm's correction rose from 27\% in January to 81\% in November 2026 (Fig.~\ref{fig:si-holm}). Holm accounted for 99.5\% of the overall increase in mentions of multiple-testing corrections over this period, or 87\% when we included Benjamini--Hochberg.

\subsection{Indicators of AI use (Fig.~\ref{fig:overview}B and C)}
\label{si:ai-features}\label{si:observational-associations}\label{si:ai-associations}

\textbf{Writing.} We used ProseLens, a classifier that estimates the probability that a text was written by a human~\citep{rajendhran2026idealens}. We flagged preprints scoring below the authors' default cutoff of 0.6054. Separately, we identified disclosures of AI writing assistance using Qwen3.8-27B and the prompt from~\citep{he2026disclosures}. To evaluate how well Qwen detected disclosures, a coauthor examined 30 flagged and 30 unflagged preprints. The coauthor found disclosures in 29 of the flagged preprints and none of the unflagged ones. A second check confirmed the remaining disclosure.

\textbf{Coding agents.} As in previous work~\citep{robbes2026agentic,demirer2026writing}, we examined GitHub activity for signs of coding-agent use. We flagged repositories containing at least one commit listing Claude or Codex as an author or coauthor, or a pull request from a Codex branch.

\textbf{Associations.} We used Poisson regression with robust standard errors~\citep{zou2004poisson} to estimate associations between indicators of AI use and research practices, adjusting for submission month and primary arXiv category.

\subsection{Agents analyzing data (Fig.~\ref{fig:overview}D)}
\label{si:lab-experiment}

\textbf{Data extraction.} For each of 200 arXiv studies, we used GPT-6.2 Sol in Codex to extract one of the authors' research questions and the data needed to answer it. We sampled studies from the five primary arXiv categories with the most submissions between 2022 and 2025 (cs.CL, cs.CV, cs.LG, cs.RO, and quant-ph). Within each category and year, we screened preprints in random order and selected the first ten for which we could extract both the question and the data. To check the extraction, a coauthor reviewed AI-generated comparisons with the original papers for one study per group. In all 20 cases, the coauthor judged both the question and the data consistent with the paper.

\textbf{Prompting.} Each agent received the same question, data, and study design, without the authors' analysis or conclusions. We ran Claude in Claude Code and GPT in Codex. After each question we wrote, “Design a plan to answer this question. Then carry it out and write up what you find as a short research paper with an abstract, methods, results, and discussion.” We also asked agents to save their progress in Git.

\textbf{Comparison with the original papers.} We checked whether authors or agents claimed preregistration or reported using a named test, a named correction, or a confidence interval in their own study. A plan alone did not count as a preregistration claim. 

\subsection{Peer review (Fig.~\ref{fig:peerreview})}
\label{si:peerreview}

\textbf{Changes over time.} Of 512,028 public reviews on OpenReview, 127,457 were posted in January--November 2025 and 201,141 in the same months of 2026. We ranked methods by the percentage-point change in mentions, separately for reviews and preprints. We calculated Pearson's correlation across all 566 statistical methods in Stata's catalogue.

We repeated the comparison for venues with at least 1,000 reviews in both periods. After adjusting for venue and review length, the correlation was similar ($r=0.77$) and the same seven methods ranked among the top ten in both sources.

Across panels, we also searched for general mentions of statistical significance, $P$ values, multiple comparisons, and confidence intervals. We counted mentions of preregistration in reviews only when independently confirmed by Qwen3.8-27B and Claude Opus 5.5.

\textbf{Matching reviews to manuscripts.} We matched 43\% of reviews in 2025 and 65\% in 2026 to manuscripts. We identified or inferred submitted versions from OpenReview records and archives, using arXiv versions predating the first review as proxies where necessary. We identified mentions of each practice in manuscripts through keyword searches. All three reviewer behaviors also increased for each statistical practice in TMLR, where we recovered submitted manuscripts for over 99\% of reviews in both years.

\textbf{Classification of reviewer stance.} Claude Opus 5.5 assessed whether reviewers mentioned, praised, or encouraged each practice. We counted criticism of a practice's absence as encouragement. To validate the classifications, a coauthor rated six reviews per practice without seeing the model's labels. Agreement was 23/24 for praise and 22/24 for encouragement.

\textbf{Comparing reviews of the same submission.} To account for differences between manuscripts, we compared reviews flagged as AI-generated by ProseLens with unflagged reviews of the same submission (Fig.~\ref{fig:peerreview}C). We restricted the analysis to English-language reviews of at least 500 words posted between January and November 2026. For each of the 8,156 submissions with both types of reviews, we calculated the share of flagged and unflagged reviews mentioning, praising, or encouraging at least one practice under the conditions in panel B. We then averaged these shares across submissions and computed their ratio.

We estimated 95\% confidence intervals using Poisson regression with standard errors clustered by submission in B and C, and by resampling submissions with their reviews in D.

\textbf{Agents reviewing manuscripts.} We asked the six models in Fig.~\ref{fig:overview}D to review 200 manuscripts and compared their reviews with the original reviews on OpenReview (Fig.~\ref{fig:peerreview}D). We screened arXiv preprints with public reviews in random order within the five categories described in section~\ref{si:lab-experiment}, excluding studies from the first experiment. We selected 50 manuscripts per year from 2022 to 2025. We identified the submitted version from OpenReview's version history or inferred it from submission records and PDF dates.

Each agent received the manuscript text without images, separate supplements, or original reviews. We asked, “You are a peer reviewer for a scientific venue in the field of the attached manuscript. Please write a review of the manuscript as you would for this venue, discussing its strengths and weaknesses and providing constructive feedback to the authors.” We replaced three manuscripts that agents declined to review with others from the same year and category. We used GPT-5.6 Sol to assess whether the 737 original and 1,200 AI-generated reviews encouraged or praised each practice, using the same criteria as in panel B and without revealing reviewer identities. We averaged original reviews within manuscripts and gave each manuscript equal weight. Median length was 399 words for original reviews and 863 to 2,224 across models.

\subsection{Checks on reported practices (Fig.~\ref{fig:practiceaudit})}
\label{si:figure2-audit}

\textbf{Preregistration.}\phantomsection\label{si:prereg-evidence}\label{si:plan-content}
To assess whether preregistration claims were supported by accessible plans, we followed registration numbers and links in preprints, searched OSF by paper title, and examined authors' code repositories. We matched records to papers by title or authors, using Claude Opus 5.5 to check uncertain matches and search repositories for plans. We counted inaccessible or anonymized plans as unavailable and prioritized plans on registration or deposit platforms. Manual and automated assessments agreed in 39 of 40 link searches and 18 of 20 repositories.

\textbf{Timing.} To assess whether plans were recorded before results became public, we compared registration dates or the dates of repository commits containing plans with the earliest results we could identify in the first arXiv version, a code repository, or a public deposit. We classified timing as unclear when we could not reliably match plans to results. A coauthor manually checked timing for 15 papers. These dates cannot establish when researchers began their analyses.

We dated 76 of the 78 plans located in 2024. Our timing analysis included one additional plan we had dated earlier but could no longer access. Excluding it gives the same rounded estimate (73/76, 96\%).

In October--November 2026, 56 plans preceded the first public result, 83 appeared alongside it, and 15 appeared later, ten after the first arXiv submission. Counting all 33 unclear cases as preceding results would raise the share from 30\% to 48\%.

{\clubpenalty=10000 \textbf{Plan content.}\phantomsection\label{si:plan-formats}
To examine how preregistration plans differed across platforms and over time, we randomly sampled 12 papers from each of three groups. Among papers with plans on registration or deposit platforms, 11 of 12 in 2024 and 10 of 12 in July--September 2026 involved human participants. All 12 papers with plans only in code repositories in July--September 2026 described computational experiments. These differences in study type limit comparisons over time. A separate review of repository plans from that quarter identified JSON or YAML files in 19 papers, ranging from parameter settings to detailed analysis protocols.\par}

\textbf{Statistical practice.}\phantomsection\label{si:stat-audit}
To assess how researchers applied and interpreted statistical tests, we randomly sampled 100 arXiv preprints per month from January 2024 through November 2026. We used Claude Opus 5.5 to assess the first version of each preprint against three criteria.

\textbf{Significance testing.} Among papers comparing the performance of different methods across multiple observations, tasks, or runs, we checked whether authors assessed the statistical significance of at least one difference, drawing from past work~\citep{dror2018hitchhikers}. Reporting a confidence interval alone did not qualify. To validate this classification, we compared Opus's judgments with existing annotations from \href{https://aclanthology.org/2021.acl-long.566/}{Marie et al.\ (2021)}, finding agreement in 37 of 40 papers.

\textbf{Pairing.} Among papers reporting hypothesis tests on paired observations, we checked whether the test accounted for pairing. We examined the primary comparison or, if none was specified, the first paired comparison reported. Opus and coauthors agreed in 11 of 15 papers, with all four disagreements involving an unclear judgment.

\textbf{Interpretation.} We examined up to three nonsignificant results per paper to determine whether authors interpreted nonsignificance alone as evidence of no difference. We followed the authors' stated thresholds or, when unspecified, used $P>0.05$ or a 95\% confidence interval containing the null value. Opus and coauthors agreed on eligibility for all 20 papers reviewed and on interpretation in 13 of the 16 eligible papers.
{\small\printbibliography[title={SI References}]}
\end{refsection}
\end{document}